\documentclass[
 reprint,
 amsmath,amssymb,
 aps,
pra,
superscriptaddress,
floatfix,
]{revtex4-2}

\usepackage{graphicx}
\usepackage{dcolumn}
\usepackage{bm}

\DeclareMathOperator{\rank}{rank}

\begin{document}

\preprint{APS/123-QED}

\title{\textbf{Environmental-Coherence-Induced Liouvillian Exceptional Points: A Collision-Model Approach} 
}%

\affiliation{%
School of Electronics and Information, Hangzhou Dianzi University, Hangzhou, 1158 2nd Street, China.
}%
\affiliation{%
Faculty of Engineering, University of Yamanashi, 4-3-11 Takeda, Kofu, 400-8511, Japan.
}%
\author{Kazunari Hashimoto}
\email{Contact author: hashimotok@yamanashi.ac.jp}
\affiliation{%
Faculty of Engineering, University of Yamanashi, 4-3-11 Takeda, Kofu, 400-8511, Japan.
}%
\author{Luyang Li}%
\affiliation{%
School of Electronics and Information, Hangzhou Dianzi University, Hangzhou, 1158 2nd Street, China.
}%
\affiliation{%
Faculty of Engineering, University of Yamanashi, 4-3-11 Takeda, Kofu, 400-8511, Japan.
}%

\date{\today}

\begin{abstract}
Liouvillian exceptional points (LEPs) arise from the interplay between coherent and dissipative dynamics in open quantum systems.
Here, we establish a microscopic mechanism by which environmental coherence induces LEPs without externally applied coherent driving.
Using a quantum collision model, we analytically determine the conditions for exceptional points in the exact discrete-time quantum channel.
In the continuous-time limit, the coherence-induced exceptional point reduces to an LEP,
where the coherent contribution originates from the quantum state of the environment rather than an external drive. Beyond the minimal model,
we further identify third-order exceptional points in the finite-step channel, revealing a richer spectral structure controlled by environmental coherence.
These results demonstrate that environmental coherence can be exploited to induce and control Liouvillian exceptional points.
\end{abstract}

\maketitle


\section{Introduction}
\label{sec:introduction}
Exceptional points (EPs) are spectral singularities of non-Hermitian operators at which both eigenvalues and their corresponding eigenvectors coalesce \cite{Heiss1990-ms,Heiss2012-is}.
Their unusual spectral and dynamical properties have attracted considerable theoretical and experimental interest \cite{Heiss1998-gh,Dembowski2001-js}.
In open quantum systems, EPs can also occur in Liouville-space superoperators generating the dynamics of density matrices \cite{Hashimoto2015-fr,Hashimoto2016-vs,Hashimoto2016-sr}.
In particular, Liouvillian exceptional points (LEPs) have been extensively studied in the framework of the Gorini-Kossakowski-Lindblad-Sudarshan (GKLS) master equations,
where they exhibit properties distinct from those of EPs associated with non-Hermitian effective Hamiltonians \cite{Minganti2019-am}.
EPs have also been investigated in discrete-time quantum channels and quantum circuits, where spectral degeneracies arise in Liouville-space superoperators describing discrete-time evolution
\cite{Brandao2026-qq,Popkov2026-cg,Wong2026-je}.
Several mechanisms for the emergence of LEPs have been identified, notably the competition between coherent driving and dissipation \cite{Am-Shallem2015-wq,Hatano2019-yn,
Arkhipov2020-bo,Seshadri2024-hd}.
Their experimental signatures and potential applications have also been investigated,
including the control of quantum thermal machines \cite{Chen2022-xk,Abo2024-gc,Khandelwal2021-zi,Zhang2022-wo,Bu2023-qa}.
While these studies have demonstrated control of EPs through coherent driving and dissipative parameters,
engineering the quantum state of the environment offers a complementary route to controlling open-system dynamics.

Reservoir engineering provides a means of controlling open quantum systems by tailoring their interactions with the environment.
Rather than treating dissipation solely as a source of decoherence, engineered reservoirs can be exploited to prepare and stabilize desired quantum states,
including entangled states \cite{Verstraete2009-oo,Krauter2011-zo}.
Beyond engineering dissipative interactions, tailoring the quantum state of the environment itself provides an additional means of controlling open-system dynamics.
In particular, nonthermal reservoirs possessing coherence, squeezing, or correlations can modify energy exchange and system dynamics beyond what is possible
with conventional thermal reservoirs \cite{Scully2003-gb,Manzano2016-xo,Manzano2018-ot,Niedenzu2016-bl,Niedenzu2018-rf,Klaers2017-sk,De-Chiara2020-cd,Micadei2019-xu}.
Environmental coherence, in particular, has been shown to influence energy transport, entanglement generation, and information backflow \cite{Li2018-he,Li2023-cg,Li2025-fi}.

Against this background, we demonstrate a further role of environmental coherence in inducing and controlling EPs in open quantum dynamics.
To this end, we employ a Markovian quantum collision model, in which a system interacts sequentially with independently prepared environmental ancillas
\cite{Rau1963,Ziman2002-ig,Scarani2002-pw}.
Collision models provide a versatile microscopic framework for open quantum dynamics, with applications ranging from thermalization and quantum thermodynamics
to non-Markovian dynamics and multipartite systems
\cite{Karevski2009-sw,Barra2015-va,Strasberg2017-we,Ciccarello2022-kp,Cattaneo2021-ny,Cattaneo2022-fe,Cusumano2022-ff,Cusumano2024-rw,Filippov2022-zt}.
In particular, collision models provide a convenient way to incorporate environmental coherence into the reduced system dynamics.

Previous studies using collision models have shown that coherence in environmental ancillas can give rise to an effective Hamiltonian contribution
to the reduced system dynamics in a continuous-time limit \cite{Rodrigues2019-ac}.
Such coherence has also been investigated as a resource in quantum thermal machines and quantum batteries \cite{Hammam2022-eo,Hammam2024-gx,Li2026-wj}.
By generating an effective coherent drive without an externally applied driving field, environmental coherence can control the balance between coherent and
dissipative contributions to the reduced dynamics, suggesting a route to the drive-dissipation competition known to produce LEPs \cite{Am-Shallem2015-wq,Hatano2019-yn}.

Here, we establish this connection by analytically
identifying coherence-controlled EPs in the exact
finite-step quantum channel for a minimal setting
of the collision model. We demonstrate the associated
transition from nonoscillatory to oscillatory relaxation
and show that the EP maximizes the asymptotic
exponential relaxation rate in the coupled
Bloch-vector sector.
In the continuous-time limit, we obtain the
corresponding GKLS generator and show that the
EP condition of the finite-step channel reduces
to that of the GKLS generator. The resulting LEP
arises from the competition between
coherence-induced effective driving and dissipation.
We further establish that environmental coherence
is necessary for the emergence of EPs in the
present model, since the reduced quantum channel
remains diagonalizable in its absence.
Finally, we extend the analysis beyond the minimal
setting and demonstrate the emergence of third-order
EPs in the finite-step quantum channel, determining
their occurrence conditions analytically and
numerically.

The remainder of this paper is organized as follows.
In Sec. II, we introduce the quantum collision model and derive the reduced dynamical map.
In Sec. III, we analytically investigate coherence-controlled EPs in a minimal setting, examine their consequences for relaxation dynamics,
and elucidate their physical origin through the continuous-time limit.
In Sec. IV, we consider a more general parameter regime and determine the conditions for the emergence of third-order EPs in the finite-step quantum channel,
both analytically and numerically. Details of the analytical derivation are provided in the Appendices.
Section V summarizes our results.

\section{Collision model}
\label{sec:collision_model}
We consider a system $S$ undergoing repeated interactions with a sequence of identical ancillas $A_1,A_2,\ldots$.
The system and the ancillas are modeled as two-level systems.
Setting \(\hbar=1\) throughout, the free Hamiltonians of the system and ancillas are given by
\begin{equation}
	H_S:=\frac{\omega_S}{2}\sigma_S^z,
	\qquad
	H_A:=\frac{\omega_A}{2}\sigma_A^z,
\end{equation}
where $\omega_S$ and $\omega_A$ denote the corresponding energy splittings, and $\sigma_{S(A)}^z$ is the Pauli $z$ operator for the system(ancilla).
The interaction between the system and an ancilla is described by
\begin{equation}
	H_I:=J(\sigma_{S}^{+}\sigma_{A}^{-}+\sigma_{S}^{-}\sigma_{A}^{+}).
\end{equation}
Here $J$ is the exchange interaction strength, and $\sigma_{S(A)}^{+}$ and $\sigma_{S(A)}^{-}$ are the raising and lowering operators for the system(ancilla).
Thus, the dynamics during each collision is generated by the total Hamiltonian
\begin{equation}
	H:=H_S+H_A+H_I.
\end{equation}

Each ancilla is independently prepared in the same state $\rho_A$ and interacts with the system for a fixed collision time $\tau$.
The unitary operator describing a single collision is therefore
\begin{equation}
	U:=e^{-iH\tau}.
\end{equation}
After each collision, the ancilla is discarded and replaced by a fresh ancilla prepared in the same state $\rho_A$.
Accordingly, if $\rho_S(n)$ denotes the state of the system after the $n$th collision, its state after the next collision is given by
\begin{equation}
	\rho_S(n+1)
	=
	\Phi\left[\rho_S(n)\right],
\end{equation}
where the single-collision dynamics is described by the completely positive and trace-preserving (CPTP) map
\begin{equation}
	\Phi[\rho_S]
	:=
	\operatorname{Tr}_{A}
	\left[
	U(\rho_S\otimes\rho_A)U^\dagger
	\right].
	\label{eq:collision_map}
\end{equation}
Since a fresh and identically prepared ancilla is used at every collision, the same collision map $\Phi$ is applied at each step.
The reduced dynamics of the system after $n$ collisions is thus described by the $n$th power of the collision map,
\begin{equation}
	\rho_S(n)=\Phi^n[\rho_S(0)].
\end{equation}

We allow the incoming ancillas to possess coherence in the eigenbasis of \(\sigma_A^z\), which coincides with the energy eigenbasis for nonzero \(\omega_A\),
and write their common state as
\begin{equation}
	\rho_A=\frac{1}{2}\left(I+a\sigma_A^x+z_A\sigma_A^z\right),
	\label{eq:ancilla_state}
\end{equation}
where $z_A$ specifies the population imbalance and $a$ determines the off-diagonal coherence.
We choose the phase reference such that $a\geq0$.
The positivity of $\rho_A$ requires
\begin{equation}
	a^2+z_A^2\leq 1.
	\label{eq:positivity}
\end{equation}

To characterize the action of the collision map on the system, we introduce the Bloch-vector representation
\begin{equation}
    \rho_S(n)
    =
    \frac{1}{2}
    \left(
        I_S+\bm{r}_{n}\cdot\bm{\sigma}_S
    \right),
\end{equation}
where $\bm{r}_n=(x_n,y_n,z_n)$ is the Bloch vector of the system after $n$ collisions and $\bm{\sigma}_S=(\sigma_S^x,\sigma_S^y,\sigma_S^z)$ is the vector of Pauli matrices for the system.
The action of a qubit channel on the Bloch vector can generally be written as an affine transformation,
\begin{equation}
    \bm{r}_{n+1}
    =
    M\bm{r}_{n}+\bm{d},
    \label{eq:affine_map}
\end{equation}
where the $3\times3$ matrix $M$ governs the evolution of Bloch-vector deviations, while the displacement vector $\bm{d}$ determines the affine contribution to the dynamics.
The eigenvalues of $M$ constitute the nontrivial spectrum of the collision channel.
In particular, exceptional points associated with these eigenvalues can be identified from the nondiagonalizability of $M$,
allowing us to analyze the spectral structure of the channel entirely within the Bloch-vector representation.
The matrices $M$ and $\bm{d}$ are uniquely determined by the collision unitary $U$ and the state $\rho_A$ of the incoming ancilla as
\begin{align}
    M_{ij}
    &=
    \frac{1}{2}
    \operatorname{Tr}_{SA}
    \left[
        (\sigma_S^i\otimes I_A)
        U(\sigma_S^j\otimes\rho_A)U^\dagger
    \right],
    \label{eq:M_general}
    \\
    d_i
    &=
    \frac{1}{2}
    \operatorname{Tr}_{SA}
    \left[
        (\sigma_S^i\otimes I_A)
        U(I_S\otimes\rho_A)U^\dagger
    \right],
    \label{eq:d_general}
\end{align}
where $i,j\in\{x,y,z\}$.

For the Hamiltonian in Eq.~(3) and the ancilla state in Eq.~(8), it is
useful to separate the contribution arising from the coherence of the
incoming ancillas. To this end, we introduce
\begin{equation}
    \Delta:=\omega_S-\omega_A,
    \;
    \bar{\omega}:=\frac{\omega_S+\omega_A}{2},
    \;
    \Omega:=\sqrt{J^2+\frac{\Delta^2}{4}}.
    \label{eq:Delta_Omega}
\end{equation}
together with
\begin{equation}
    C:=\cos(\Omega\tau),
    \qquad
    R:=\frac{\sin(\Omega\tau)}{\Omega},
    \qquad
    \phi:=\bar{\omega}\tau.
    \label{eq:C_R_phi}
\end{equation}
For compactness, we also define
\begin{equation}
\begin{aligned}
A &:= C\cos\phi-\frac{\Delta R}{2}\sin\phi,\\
B &:= C\sin\phi+\frac{\Delta R}{2}\cos\phi.
\end{aligned}
\label{eq:general_AB}
\end{equation}
The linear part of the collision map is then
\begin{equation}
M=
\begin{pmatrix}
A & -B & aJR\sin\phi\\
B & A & -aJR\cos\phi\\
\frac{a\Delta JR^2}{2} & aCJR
& C^2+\frac{\Delta^2R^2}{4}
\end{pmatrix}.
\label{eq:M}
\end{equation}
The displacement vector takes the particularly simple form
\begin{equation}
    \bm d
    =
    \begin{pmatrix}
        0\\
        0\\
        z_AJ^2R^2
    \end{pmatrix}.
    \label{eq:d_explicit}
\end{equation}
A derivation of Eqs.~(\ref{eq:M}) and (\ref{eq:d_explicit}) for arbitrary $\omega_S$ and $\omega_A$ is given in Appendix~\ref{app:general_map}.

Equation~\eqref{eq:M} shows that ancilla coherence $a$ couples the transverse $(x,y)$ and longitudinal $z$ components of the Bloch vector,
thereby modifying the relaxation spectrum.
In contrast, the population imbalance $z_A$ enters only through the displacement $\bm{d}$ and does not affect the eigenvalues of $M$.

\section{Coherence-induced exceptional point}
\label{sec:minimal_EP}
\subsection{Exceptional point in the minimal collision model}
\label{subsec:minimal_model}

We now specialize the general collision model introduced in Sec.~\ref{sec:collision_model}
to a minimal setting in which the role of the ancilla coherence can be isolated analytically. 
We set the free Hamiltonians of both the system and the ancillas to zero,
\begin{equation}
    \omega_S=\omega_A=0.
    \label{eq:minimal_condition}
\end{equation}
The dynamics during each collision is then generated solely by the exchange interaction,
\begin{equation}
    H=H_I
    =
    J\left(
        \sigma_S^+\sigma_A^-
        +
        \sigma_S^-\sigma_A^+
    \right).
    \label{eq:minimal_H}
\end{equation}
Although the vanishing ancilla Hamiltonian makes the energy eigenbasis nonunique, the exchange interaction singles out the eigenbasis of $\sigma_A^z$ as the excitation basis.
The parameter $a$ therefore characterizes coherence relative to the basis selected by the interaction.
This choice removes the free evolution during each collision and reduces the Bloch matrix to a block-diagonal form.
It allows the role of ancilla coherence in the exceptional-point transition to be examined analytically as shown below.

Under the simplification in Eq.~(19),
the quantities in Eqs.~(14) and (15)
reduce to $\Delta=0$, $\Omega=J$,
$C=\cos(J\tau)$, and $\phi=0$.
Introducing $S:=\sin(J\tau)$ for convenience,
the affine map in Eq.~(11) becomes
\begin{equation}
    M=
    \begin{pmatrix}
        C & 0 & 0\\
        0 & C & -aS\\
        0 & aCS & C^2
    \end{pmatrix},
    \qquad
    \bm d=
    \begin{pmatrix}
        0\\
        0\\
        z_A S^{2}
    \end{pmatrix}.
    \label{eq:minimal_affine_map}
\end{equation}
For the minimal model, the Bloch matrix takes the block-diagonal form $M=C\oplus M_{yz}$.
The $x$ component is decoupled, while the coherence-induced coupling is confined to the $(y,z)$ sector.
The corresponding $2\times2$ block is
\begin{equation}
    M_{yz}
    :=
    \begin{pmatrix}
        C & -aS\\
        aCS & C^2
    \end{pmatrix}.
    \label{eq:Myz}
\end{equation}
The displacement proportional to $z_A$ determines the stationary position of the affine dynamics but does not enter $M_{yz}$ and hence does
not affect its eigenvalues.

The two eigenvalues of $M_{yz}$ are
\begin{equation}
    \lambda_{\pm}
    =
    \frac{C+C^2}{2}
    \pm
    \frac{1}{2}
    \sqrt{
        C^2(1-C)^2-4a^2CS^2
    }.
    \label{eq:lambda_pm}
\end{equation}
We define the corresponding discriminant as
\begin{equation}
    \mathcal{D}
    :=
    C^2(1-C)^2-4a^2CS^2.
    \label{eq:discriminant}
\end{equation}
For $\mathcal{D}>0$, the two eigenvalues are real and distinct,
whereas for $\mathcal{D}<0$ they form a complex-conjugate pair.
The boundary between these two regimes occurs when
\begin{equation}
    \mathcal{D}=0.
    \label{eq:EP_discriminant}
\end{equation}

Restricting ourselves to $0<C<1$, the
critical value of the ancilla coherence obtained from
Eq.~(\ref{eq:EP_discriminant}) is
\begin{equation}
    a_{\mathrm{EP}}
    =
    \frac{1}{2}
    \sqrt{
        \frac{C(1-C)}{1+C}
    }.
    \label{eq:a_EP}
\end{equation}
The critical coherence satisfies $0<a_{\mathrm{EP}}\leq(\sqrt{2}-1)/2<1$ for $0<C<1$, and hence the EP2 is accessible with a physical ancilla state,
for example, by choosing $z_A=0$.
For the critical coherence, the two eigenvalues coalesce at
\begin{equation}
    \lambda_{\mathrm{EP}}
    =
    \frac{C(1+C)}{2}.
    \label{eq:lambda_EP}
\end{equation}

The degeneracy at $a=a_{\mathrm{EP}}$ is not an ordinary spectral
degeneracy.  Indeed,
\begin{equation}
    M_{yz}-\lambda_{\mathrm{EP}}I
    =
    \begin{pmatrix}
        \dfrac{C-C^2}{2} & -a_{\mathrm{EP}}S\\[2mm]
        a_{\mathrm{EP}}CS & -\dfrac{C-C^2}{2}
    \end{pmatrix}.
    \label{eq:Myz_EP_defect}
\end{equation}
For $0<C<1$, this matrix is nonzero, while Eq.~(\ref{eq:EP_discriminant}) implies $\det\left(M_{yz}-\lambda_{\mathrm{EP}}I\right)=0$.
Thus, $\rank\left(M_{yz}-\lambda_{\mathrm{EP}}I\right)=1$.
The rank-nullity theorem then gives
\begin{equation}
    \dim\ker\left(M_{yz}-\lambda_{\mathrm{EP}}I\right)
    =
    2-\rank\left(M_{yz}-\lambda_{\mathrm{EP}}I\right)
    =
    1.
\end{equation}
The eigenvalue $\lambda_{\mathrm{EP}}$ consequently has algebraic multiplicity $m_{\rm alg}=2$ but geometric multiplicity $m_{\rm geo}=1$.
The two eigenvectors coalesce, and $M_{yz}$ becomes nondiagonalizable.
The critical point defined by Eq.~(\ref{eq:a_EP}) is thus a second-order EP (EP2).
Since $0<\lambda_{\mathrm{EP}}<C<1$, the remaining eigenvalue $C$ is distinct from the defective eigenvalue.
The Jordan normal form of $M$ is therefore $J_1(C)\oplus J_2(\lambda_{\mathrm{EP}})$,
where $J_m(\lambda)$ denotes the $m\times m$ Jordan block with eigenvalue $\lambda$.
The additional eigenvalue $1$ associated with trace preservation does not alter this EP2 structure.

In summary, the $3\times3$ matrix $M$ has eigenvalues $\{C,\lambda_+,\lambda_-\}$, where $\lambda_\pm$ are given by Eq.~\eqref{eq:lambda_pm}.
For $a<a_{\mathrm{EP}}$, the two eigenvalues $\lambda_\pm$ are real and distinct.
They coalesce at $a=a_{\mathrm{EP}}$, where the corresponding eigenvectors also merge and the map becomes nondiagonalizable in the $(y,z)$ sector.
Upon further increasing $a$, $\lambda_\pm$ split into a complex-conjugate pair.
Thus, the coherence carried by the incoming ancillas induces an exceptional point in the finite-step quantum channel.
In the following subsection, we examine how this spectral transition manifests itself in the finite-step relaxation dynamics.

\subsection{Dynamics across the exceptional point}
\label{subsec:ep_dynamics}
We now examine how the exceptional point manifests itself in
the finite-step dynamics. To separate the relaxation dynamics
from the affine contribution in Eq.~(\ref{eq:affine_map}),
we introduce the shifted Bloch vector
\begin{equation}
    \delta\bm{r}_n
    :=
    \bm{r}_n-\bm{r}_{\mathrm{ss}},
\end{equation}
where the stationary state satisfies
\begin{equation}
    \bm{r}_{\mathrm{ss}}
    =
    M\bm{r}_{\mathrm{ss}}+\bm{d}.
\end{equation}

For the minimal model, the stationary Bloch
vector is

\begin{align}
    x_{\mathrm{ss}} &= 0, \nonumber\\
    y_{\mathrm{ss}} &=
    -\frac{aSz_A}{1-C+a^2C}, \nonumber\\
    z_{\mathrm{ss}} &=
    \frac{(1-C)z_A}{1-C+a^2C}.
    \label{eq:stationary_bloch}
\end{align}
The shifted Bloch vector then obeys the homogeneous map
\begin{equation}
    \delta\bm{r}_{n+1}
    =
    M\delta\bm{r}_n,
\end{equation}
whose solution after $n$ collisions is
\begin{equation}
    \delta\bm{r}_n
    =
    M^n\delta\bm{r}_0.
    \label{eq:homogeneous_map}
\end{equation}

In the minimal model, the matrix $M$ has the block-diagonal structure $M=C\oplus M_{yz}$, where $M_{yz}$ is given by Eq.~(\ref{eq:Myz}).
The $x$ component is therefore decoupled from the $(y,z)$ sector and relaxes with the eigenvalue $C=\cos(J\tau)$.
The remaining two eigenvalues, $\lambda_\pm$ in Eq.~(\ref{eq:lambda_pm}), determine the relaxation within the $(y,z)$ sector.
Away from the exceptional point, $\lambda_+\neq\lambda_-$, and $M$ is diagonalizable.
The spectral projectors of $M_{yz}$ are
\begin{equation}
    p_\pm
    :=
    \frac{M_{yz}-\lambda_\mp I_2}
    {\lambda_\pm-\lambda_\mp}.
    \label{eq:projectors_yz}
\end{equation}
Introducing the corresponding projectors in the full three-dimensional Bloch space,
\begin{equation}
    P_0:=I_1\oplus 0_2,
    \qquad
    P_\pm:=0_1\oplus p_\pm,
    \label{eq:projectors_full}
\end{equation}
where $I_m$ and $0_m$ denote the $m\times m$ identity and zero matrices, respectively, we obtain
\begin{equation}
    M^n
    =
    C^nP_0
    +
    \lambda_+^nP_+
    +
    \lambda_-^nP_-.
\end{equation}
Thus, for $a\neq a_{\mathrm{EP}}$, the dynamics of the shifted Bloch vector is
\begin{equation}
    \delta\bm{r}_n
    =
    \left(
        C^nP_0
        +
        \lambda_+^nP_+
        +
        \lambda_-^nP_-
    \right)\delta\bm{r}_0.
    \label{eq:dynamics_distinct}
\end{equation}
The first term describes the exponential relaxation of the decoupled $x$ component,
whereas the remaining terms exhibit qualitatively different behavior on the two sides of the exceptional point.

For $a<a_{\mathrm{EP}}$, the discriminant $\mathcal{D}$ is positive and the eigenvalues are real and distinct.
For $0<C<1$, the eigenvalues satisfy $0<\lambda_-<\lambda_+<1$.
Together with $0<C<1$, Eq.~(\ref{eq:dynamics_distinct}) therefore describes a superposition of three exponentially decaying modes without oscillations.
This regime corresponds to overdamped relaxation in discrete time.

At $a=a_{\mathrm{EP}}$, the two eigenvalues coalesce at $\lambda_{\mathrm{EP}}$ given by Eq.~\eqref{eq:lambda_EP}, and $M_{yz}$ becomes nondiagonalizable.
The spectral decomposition in Eq.~\eqref{eq:dynamics_distinct} is then no longer applicable.
Instead, we introduce the nilpotent matrix
\begin{equation}
    N
    :=
    0_1\oplus
    \left(
        M_{yz}-\lambda_{\mathrm{EP}}I_2
    \right),
    \label{eq:nilpotent_N}
\end{equation}
which satisfies $N^2=0_3$ and $P_0N=NP_0=0_3$.
The matrix $M$ can consequently be decomposed as
\begin{equation}
    M
    =
    CP_0
    +
    \lambda_{\mathrm{EP}}(I_3-P_0)
    +
    N.
    \label{eq:M_Jordan_EP}
\end{equation}
Using the nilpotency of $N$, its $n$th power becomes
\begin{equation}
    M^n
    =
    C^nP_0
    +
    \lambda_{\mathrm{EP}}^n(I_3-P_0)
    +
    n\lambda_{\mathrm{EP}}^{n-1}N.
    \label{eq:M_yz_power_EP}
\end{equation}
The shifted Bloch vector therefore evolves as
\begin{equation}
    \delta\bm{r}_n
    =
    \left[
        C^nP_0
        +
        \lambda_{\mathrm{EP}}^n(I_3-P_0)
        +
        n\lambda_{\mathrm{EP}}^{n-1}N
    \right]\delta\bm{r}_0.
    \label{eq:dynamics_EP}
\end{equation}
The term proportional to $n\lambda_{\mathrm{EP}}^{n-1}$ is a polynomial correction to exponential relaxation arising from the nontrivial Jordan block of $M$.
This is the discrete-time analogue of critically damped relaxation.

For $a>a_{\mathrm{EP}}$, the discriminant is negative
and the eigenvalues form a complex-conjugate pair,
\begin{equation}
    \lambda_\pm
    =
    r e^{\pm i\varphi}.
    \label{eq:complex_eigenvalues}
\end{equation}
Their common modulus is
\begin{equation}
    r
    :=
    \sqrt{\det M_{yz}}
    =
    \sqrt{C\left(C^2+a^2S^2\right)},
    \label{eq:eigenvalue_modulus}
\end{equation}
and their phase is
\begin{equation}
    \varphi
    :=
    \arccos
    \left[
        \frac{C(1+C)}
        {2\sqrt{C\left(C^2+a^2S^2\right)}}
    \right].
    \label{eq:eigenvalue_phase}
\end{equation}
Equation~(\ref{eq:dynamics_distinct}) can therefore
be written as
\begin{equation}
    \delta\bm{r}_n
    =
    \left[C^nP_0
    +
    r^n
    \left(
        e^{in\varphi}P_+
        +
        e^{-in\varphi}P_-
    \right)
    \right]\delta\bm{r}_0.
    \label{eq:dynamics_oscillatory}
\end{equation}
For a physical ancilla state satisfying Eq.~\eqref{eq:positivity} and $0<C<1$, the eigenvalue modulus satisfies $0<r<1$.
Hence, the factor $r^n$ determines the exponential decay envelope, while $\varphi$ gives the oscillation phase per collision.
The corresponding oscillation scale, expressed in collision steps, is $N_{\mathrm{osc}}=2\pi/\varphi$.
This regime exhibits underdamped relaxation, characterized by exponentially damped oscillations.

We next examine the asymptotic relaxation rate in the
coupled $(y,z)$ sector. In discrete-time dynamics,
the asymptotic exponential decay rate is determined
by the eigenvalue of largest modulus.
For $a<a_{\mathrm{EP}}$, this is $\lambda_+$ in
Eq.~\eqref{eq:lambda_pm}, which decreases monotonically with $a$.
For $a>a_{\mathrm{EP}}$, the two eigenvalues have
the common modulus $r$ in Eq.~\eqref{eq:eigenvalue_modulus}, which increases
monotonically with $a$.
Consequently, the spectral radius of $M_{yz}$ is
minimized at $a=a_{\mathrm{EP}}$, where it equals
$\lambda_{\mathrm{EP}}$.
When this coherence is accessible under the
physicality constraint $a^2+z_A^2\leq1$, the EP
therefore yields the fastest asymptotic exponential
relaxation in the coupled $(y,z)$ sector.
The polynomial prefactor associated with the Jordan
block does not affect this exponential decay rate.

\begin{figure}[t]
    \centering
    \includegraphics[width=1\linewidth]{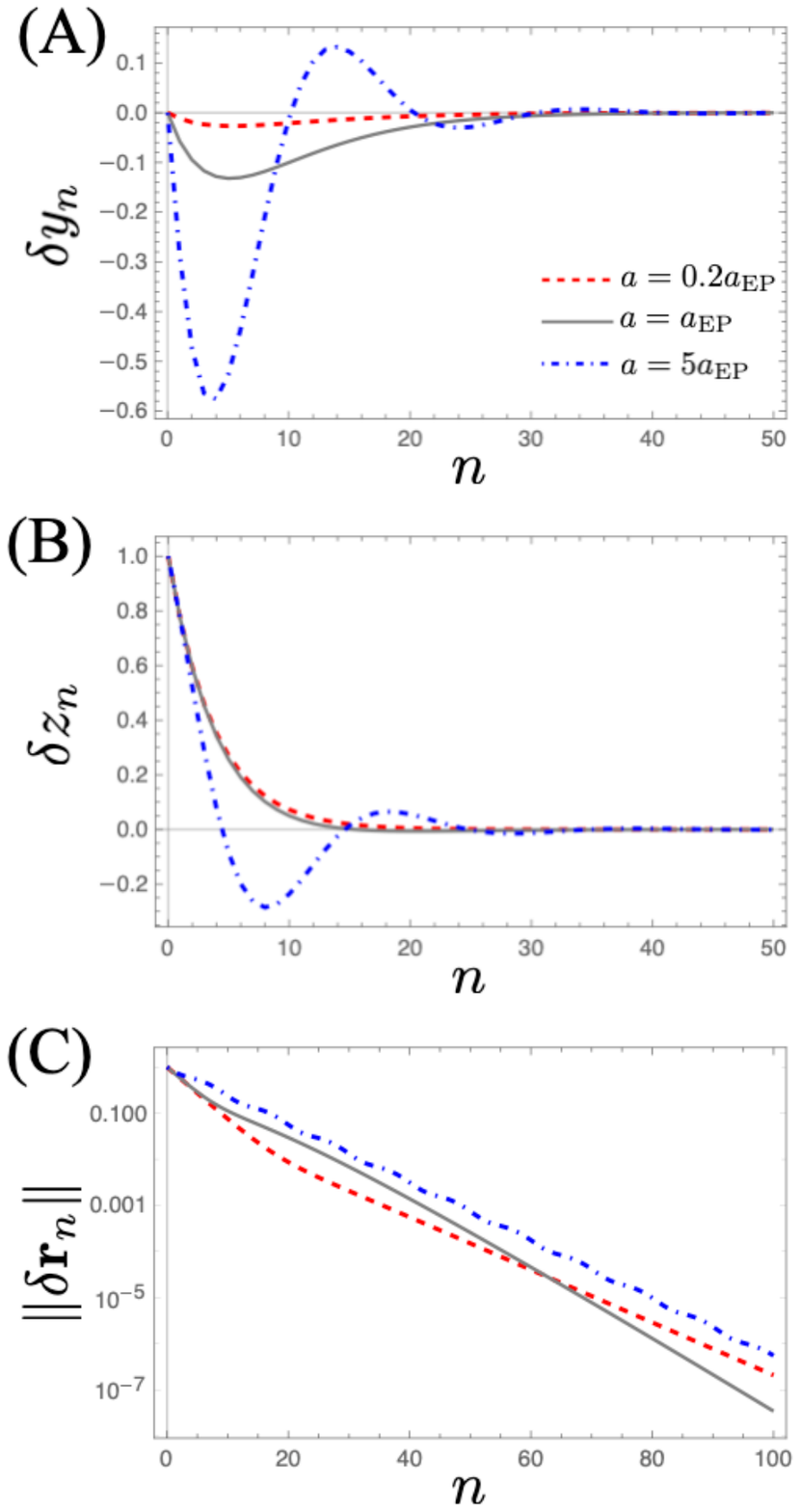}
    \caption{
        Finite-step relaxation dynamics of the shifted Bloch vector across the exceptional point.
        (a)~Evolution of the $y$ component $\delta y_n$.
        (b)~Evolution of the $z$ component $\delta z_n$.
        (c)~Norm $\|\delta\bm{r}_n\|$ on a logarithmic scale.
        The red dashed, gray solid, and blue dot-dashed curves correspond to $a=0.2a_{\mathrm{EP}}$ (overdamped), $a=a_{\mathrm{EP}}$ (critical damping),
        and $a=5a_{\mathrm{EP}}$ (underdamped), respectively.
        The parameters are $J\tau=0.5$, $z_A=0$, and $\delta\bm{r}_0=(0,0,1)^T$.
        Panels (a) and (b) display the first 50 collisions, highlighting the onset of damped oscillations beyond the exceptional point,
        while panel (c) extends to 100 collisions to resolve the long-time relaxation.
        For the chosen initial state, the critically damped trajectory eventually decays faster than the other two trajectories,
        consistent with the minimum spectral radius of $M_{yz}$ at the exceptional point.
    }
    \label{fig:ep_dynamics}
\end{figure}
To illustrate these analytical results, we compare the finite-step dynamics of the shifted Bloch vector for three values of the ancilla coherence:
$a=0.2a_{\mathrm{EP}}$, $a=a_{\mathrm{EP}}$, and $a=5a_{\mathrm{EP}}$, corresponding to the overdamped, critically damped, and underdamped regimes, respectively.
Figure~\ref{fig:ep_dynamics} shows the results for $J\tau=0.5$, $z_A=0$, and $\delta\bm{r}_0=(0,0,1)^T$. Since the $x$ component is decoupled from the $(y,z)$ sector,
we choose $\delta x_0=0$ to isolate the exceptional-point dynamics.

Figures~\ref{fig:ep_dynamics}(a) and \ref{fig:ep_dynamics}(b) show the evolution of $\delta y_n$ and $\delta z_n$, respectively.
Below the exceptional point, both components exhibit nonoscillatory relaxation governed by a superposition of real exponential modes.
Above the exceptional point, damped oscillations emerge as the two eigenvalues become a complex-conjugate pair.
The critically damped trajectory lies at the boundary between these two qualitatively distinct behaviors.

Figure~\ref{fig:ep_dynamics}(c) compares the norm $\|\delta\bm{r}_n\|$ on a logarithmic scale over a longer range of collision numbers.
Although the Jordan-block contribution makes the relaxation at the exceptional point relatively slow at early times,
the critically damped trajectory eventually decays faster than the other two trajectories.
This behavior is consistent with the minimum spectral radius of $M_{yz}$ at the exceptional point established above,
which yields the fastest asymptotic exponential relaxation in the coupled $(y,z)$ sector.
This optimization is restricted to the coupled \((y,z)\) sector: since the decoupled \(x\) component has eigenvalue \(C>\lambda_{\mathrm{EP}}\),
the EP2 does not uniquely minimize the spectral radius of the full Bloch matrix.

\subsection{Continuous-time limit}
\label{subsec:continuous_limit}
We now examine the continuous-time limit to identify the microscopic mechanism by which coherence in the incoming ancillas induces a Liouvillian EP (LEP).
In this limit, the collision model yields a GKLS master equation,
allowing us to relate the ancilla coherence and the system--ancilla interaction directly to the coherent and dissipative contributions to the generator.

To obtain a finite dissipative contribution as the collision time $\tau$ tends to zero, we introduce the weak-collision scaling
\begin{equation}
    J=\frac{g}{\sqrt{\tau}},
    \label{eq:weak_collision_scaling}
\end{equation}
where $g>0$ is kept fixed as $\tau\rightarrow0$.
The collision angle $\theta=J\tau$ then becomes
\begin{equation}
    \theta=g\sqrt{\tau},
\end{equation}
and hence
\begin{align}
    C
    &=
    \cos(g\sqrt{\tau})
    =
    1-\frac{g^2}{2}\tau+O(\tau^2),
    \label{eq:C_continuous}
    \\
    S
    &=
    \sin(g\sqrt{\tau})
    =
    g\sqrt{\tau}+O(\tau^{3/2}).
    \label{eq:S_continuous}
\end{align}

In the matrix $M$ in Eq.~(\ref{eq:minimal_affine_map}), the terms that couple the $y$ and $z$ components are proportional to $aS$.
Since $S=O(\sqrt{\tau})$, a finite coherence-induced contribution to the continuous-time dynamics requires the scaling
\begin{equation}
    a=\kappa\sqrt{\tau},
    \label{eq:coherence_scaling}
\end{equation}
where $\kappa\geq0$ is kept fixed as $\tau\to0$,
consistent with the convention $a\geq0$ introduced
in Sec.~\ref{sec:collision_model}.
For fixed nonzero $\kappa$, the positivity condition for the ancilla state is satisfied for sufficiently small $\tau$ provided that $|z_A|<1$.
Although the coherence $a$ of each incoming ancilla vanishes as $\tau\to0$, its contribution to the continuous-time dynamics remains finite.
Indeed, the coherence-induced coupling scales as $aS=\kappa g\tau+O(\tau^2)$ and therefore survives upon dividing the change per collision by $\tau$, as shown below.

Substituting Eqs.~(\ref{eq:C_continuous})--(\ref{eq:coherence_scaling}) into the finite-step map and retaining terms up to first order in $\tau$, we obtain
\begin{align}
    x_{n+1}-x_n
    &=
    -\frac{g^2}{2}\tau x_n+O(\tau^2),
    \label{eq:continuous_expansion_x}
    \\
    y_{n+1}-y_n
    &=
    \tau
    \left(
        -\frac{g^2}{2}y_n-\kappa g z_n
    \right)
    +O(\tau^2),
    \label{eq:continuous_expansion_y}
    \\
    z_{n+1}-z_n
    &=
    \tau
    \left(
        \kappa g y_n-g^2z_n+g^2z_A
    \right)
    +O(\tau^2).
    \label{eq:continuous_expansion_z}
\end{align}
Introducing the continuous time $t=n\tau$ and taking
$\tau\rightarrow0$ gives
\begin{equation}
    \frac{d}{dt}
    \begin{pmatrix}
        x\\
        y\\
        z
    \end{pmatrix}
    =
    \begin{pmatrix}
        -\dfrac{g^2}{2} & 0 & 0\\[2mm]
        0 & -\dfrac{g^2}{2} & -\kappa g\\[2mm]
        0 & \kappa g & -g^2
    \end{pmatrix}
    \begin{pmatrix}
        x\\
        y\\
        z
    \end{pmatrix}
    +
    \begin{pmatrix}
        0\\
        0\\
        g^2z_A
    \end{pmatrix}.
    \label{eq:continuous_bloch}
\end{equation}

The $x$ component remains decoupled, while the ancilla coherence generates the off-diagonal terms $\pm\kappa g$ coupling the $y$ and $z$ components.
These terms describe a coherent rotation in the $(y,z)$ plane superimposed on dissipative relaxation.
Equivalently, the continuous-time dynamics can be written in Lindblad form with the effective Hamiltonian
\begin{equation}
    H_{\mathrm{eff}}
    :=
    \frac{\kappa g}{2}\sigma_S^x.
    \label{eq:Heff_main}
\end{equation}
The effective Hamiltonian originates from the mean
interaction with the coherent ancillas,
$\operatorname{Tr}_A[H_I(I_S\otimes\rho_A)]
=(Ja/2)\sigma_S^x$,
which remains finite under the weak-collision scaling.
Thus, environmental coherence generates an effective
coherent drive without an externally applied driving
field. In contrast, the dissipative contribution
describes excitation and relaxation processes with
rates proportional to $g^2$, arising from the same
system--ancilla interaction.
The corresponding GKLS master equation is derived
in Appendix~\ref{app:lindblad_form}.
The competition between coherence-induced driving
and dissipation provides the mechanism for the LEP
derived below.

The spectral transition associated with the exceptional point is therefore determined by the $(y,z)$ block of the Bloch generator,
\begin{equation}
    L_{yz}
    =
    \begin{pmatrix}
        -\dfrac{g^2}{2} & -\kappa g\\[2mm]
        \kappa g & -g^2
    \end{pmatrix}.
    \label{eq:L_yz}
\end{equation}
Its eigenvalues are
\begin{equation}
    \mu_\pm
    =
    -\frac{3g^2}{4}
    \pm
    \sqrt{
        \frac{g^4}{16}
        -
        \kappa^2g^2
    }.
    \label{eq:continuous_eigenvalues}
\end{equation}
They coalesce when
\begin{equation}
    \kappa
    =
    \kappa_{\mathrm{EP}}
    :=
    \frac{g}{4},
    \label{eq:kappa_EP}
\end{equation}
at the eigenvalue
\begin{equation}
    \mu_{\mathrm{EP}}
    =
    -\frac{3g^2}{4}.
    \label{eq:mu_EP}
\end{equation}
At $\kappa=\kappa_{\mathrm{EP}}$, $L_{yz}-\mu_{\mathrm{EP}}I$ is nonzero and has a one-dimensional kernel.
The two eigenvectors therefore coalesce together with the eigenvalues, giving a second-order LEP (LEP2).
For $\kappa<\kappa_{\mathrm{EP}}$, the two eigenvalues are real and distinct, whereas for $\kappa>\kappa_{\mathrm{EP}}$ they form a complex-conjugate pair.

Finally, the continuous-time exceptional point follows directly from the finite-step result in Eq.~\eqref{eq:a_EP}.
Substituting the weak-collision expansion of $C$ into that expression gives
\begin{equation}
    a_{\mathrm{EP}}
    =
    \frac{g}{4}\sqrt{\tau}
    +O(\tau^{3/2}).
    \label{eq:a_EP_continuous}
\end{equation}
Consequently,
\begin{equation}
    \lim_{\tau\rightarrow0}
    \frac{a_{\mathrm{EP}}}{\sqrt{\tau}}
    =
    \frac{g}{4}
    =
    \kappa_{\mathrm{EP}}.
    \label{eq:EP_correspondence}
\end{equation}
The finite-step EP2 is obtained by choosing $a=a_{\mathrm{EP}}(\tau)$ at each collision time,
whereas fixing $\kappa=\kappa_{\mathrm{EP}}$ yields an EP2 only in the continuous-time limit, not necessarily at finite $\tau$.
Thus, under the weak-collision scaling, the EP2 condition for the finite-step quantum channel reduces to the LEP2 condition for the corresponding GKLS generator in the continuous-time limit.
Although both EPs arise from the coalescence of eigenmodes of superoperators acting in Liouville space, they characterize discrete-time evolution and continuous-time dynamics, respectively.
This establishes a microscopic route to an LEP in which the coherent drive responsible for mode coalescence is supplied by environmental coherence rather than imposed directly on the system.

\section{Exceptional-point structure beyond the minimal model}
\label{sec:general_EP}
In Sec.~\ref{sec:minimal_EP}, we demonstrated that environmental coherence induces EPs in the finite-step collision map and established their connection
to LEPs of the corresponding GKLS generator in the continuous-time limit.
We now examine how the exceptional-point structure extends beyond the minimal setting when the free Hamiltonians of the system and ancillas are included.

For general system and ancilla frequencies, the Bloch matrix need not retain the block-diagonal structure of the minimal model.
The resulting coupling among all three Bloch components allows higher-order spectral degeneracies,
including third-order exceptional points of the finite-step collision map.

We first note that, as shown in Appendix C, ancilla coherence is necessary for the occurrence of EPs in the present model: when $a=0$,
the Bloch matrix remains diagonalizable even at spectral degeneracies.
We therefore focus on $a\neq0$ below.
For the classification below, we introduce the dimensionless parameter $k:=J^2R^2$, where $R$ is defined in Eq.~\eqref{eq:C_R_phi}.
By construction, $0\leq k\leq1$.

The spectral regimes are distinguished by the cubic discriminant
\begin{equation}
    D:=
    \prod_{i<j}(\lambda_i-\lambda_j)^2,
    \label{eq:general_discriminant}
\end{equation}
where $\lambda_i$ are the three eigenvalues of $M$.
Since $M$ is real, $D>0$ corresponds to three distinct
real eigenvalues, whereas $D<0$ corresponds to one real
eigenvalue and a complex-conjugate pair.
Spectral degeneracies occur at $D=0$.

To distinguish double and triple degeneracies, we write
the characteristic equation in the depressed-cubic form
$x^3+px+q=0$, whose discriminant is
$D=-4p^3-27q^2$.
The coefficients $p$ and $q$ are given explicitly in
Appendix~\ref{app:degeneracies}.
A double degeneracy occurs when $D=0$ and
$(p,q)\neq(0,0)$, whereas a triple degeneracy requires
$p=q=0$.

As proved in Appendix~\ref{app:degeneracies}, for
$a\neq0$ and $0<k<1$, every degenerate eigenvalue
has geometric multiplicity one.
Consequently, a double degeneracy constitutes an EP2,
while a triple degeneracy forms a single third-order
Jordan block and constitutes an EP3.
The third-order Jordan block also has a distinct
dynamical consequence: at an EP3, the finite-step
evolution contains contributions proportional to
$n(n-1)\lambda_{\mathrm{tr}}^{n-2}$, in addition
to the terms linear in $n$ characteristic of an EP2.

\begin{figure}[t]
    \centering
    \includegraphics[width=1\linewidth]{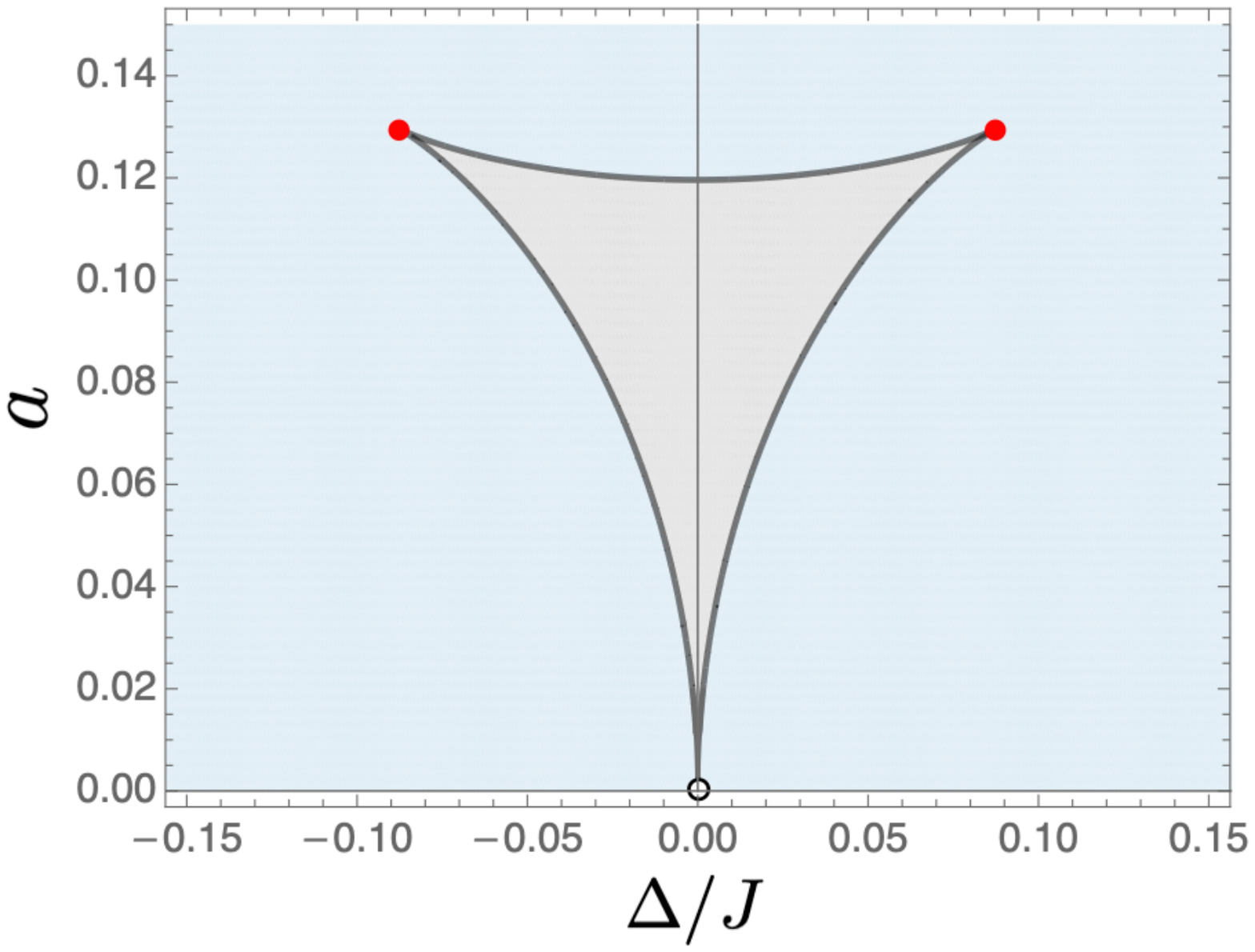}
    \caption{
        Exceptional-point structure of the general collision
        model in the $(\Delta/J,a)$ parameter plane for
        $J\tau=0.5$ and $\bar{\omega}=0$.
        The gray region contains three distinct real
        eigenvalues of the Bloch matrix, whereas the
        light-blue region contains one real eigenvalue
        and a complex-conjugate pair.
        The solid boundaries correspond to second-order
        exceptional points (EP2s).
        The red dots indicate third-order exceptional
        points (EP3s), where all three eigenvalues
        coalesce.
        The open circle at the origin denotes a
        nonexceptional degeneracy at $a=0$,
        which is excluded from the EP curves.
    }
    \label{fig:general_EP}
\end{figure}
To illustrate this structure in the physical parameter space, we consider the representative case $\bar{\omega}=0$ and $J\tau=0.5$.
We also set $z_A=0$ to ensure that arbitrary $0\leq a\leq1$ correspond to physical ancilla states while the exceptional-point locations themselves are independent of $z_A$.
Figure~\ref{fig:general_EP} shows the spectral regimes in the $(\Delta/J,a)$ plane.
The enclosed gray region has three distinct real eigenvalues, whereas the surrounding light-blue region has one real eigenvalue and a complex-conjugate pair.

The EP2 boundaries consist of an upper branch connecting two EP3s and two lower branches extending toward the origin.
The EP3s are located at $(\Delta/J,a)\simeq(\pm0.087635,0.129605)$.
Near each EP3, the EP2 boundaries exhibit a cusp-type structure characteristic of a third-order spectral degeneracy.
The algebraic origin of this structure and its relation to Fig.~\ref{fig:general_EP} are discussed in Appendix~\ref{app:degeneracies}.

The two lower EP2 branches approach the origin as $a\to0$.
At $(\Delta/J,a)=(0,0)$, the Bloch matrix has a doubly degenerate eigenvalue $C=\cos(J\tau)$ and a distinct eigenvalue $C^2$.
This degeneracy is not exceptional because the matrix remains diagonalizable. The excluded limiting point is indicated by the open circle in Fig.~\ref{fig:general_EP}.

The classification derived in Appendix~\ref{app:degeneracies} applies to arbitrary mean frequencies whenever the corresponding spectral degeneracies occur.
As shown in Appendix~\ref{app:degeneracies},
the Jacobian of $(p,q)$ with respect to $(\Delta/J,a)$ is nonsingular at both EP3s in Fig.~\ref{fig:general_EP}.
The implicit function theorem therefore guarantees that these EP3s persist, with continuously varying locations in the parameter plane,
under sufficiently small changes in $\bar{\omega}$.
Changing $\bar{\omega}$ modifies the phase $\phi=\bar{\omega}\tau$ and hence the coefficients of the Bloch matrix, while leaving $k$ unchanged.
We therefore use $\bar{\omega}=0$ to illustrate the EP2 and EP3 structure,
while the classification established in Appendix~\ref{app:degeneracies} remains applicable at arbitrary mean frequencies.

Finally, the boundary cases $k=0$ and $k=1$ are treated separately in Appendix~\ref{app:degeneracies}.
For $k=0$, the Bloch matrix is diagonalizable even at spectral degeneracies.
For $k=1$ and $a\neq0$, it has a triple zero eigenvalue with Jordan structure $J_2(0)\oplus J_1(0)$, rather than a single third-order Jordan block.
Thus, the triple degeneracy at $k=1$ and $a\neq0$ contains a second-order Jordan block but does not constitute an EP3.
This illustrates that the algebraic multiplicity of an eigenvalue alone does not determine the order of an exceptional point.

\section{Discussion and conclusion}
\label{sec:discussion_conclusion}
We have established environmental coherence as
a mechanism for inducing and controlling
Liouvillian exceptional points in open quantum
systems. Using a microscopic collision model,
we demonstrated that coherence in the incoming
environmental ancillas induces EPs in the exact
finite-step quantum channel.
Under the weak-collision scaling, the
coherence-induced EP2 reduces to a Liouvillian
EP2 of the corresponding GKLS generator.
These results identify environmental coherence
as a means of realizing LEPs without an
externally applied coherent drive.

The underlying mechanism can be understood
in relation to the EPs of coherently driven
dissipative two-level systems studied by
Am-Shallem et al.~\cite{Am-Shallem2015-wq}.
In their model, an externally applied coherent
drive competes with dissipation to produce EPs
in the Bloch dynamics.
In contrast, the effective coherent drive in our model originates from the coherence of the environmental ancillas.
As shown in Sec.~\ref{subsec:continuous_limit}, ancilla
coherence generates an effective Hamiltonian
in the continuous-time limit, consistent with
the mechanism identified by Rodrigues
et al.~\cite{Rodrigues2019-ac}.
The resulting LEP thus arises from the same
drive--dissipation competition, with
environmental coherence controlling the
effective driving strength.

The dynamical consequences of coherence-induced
EPs are also related to the critical relaxation
behavior investigated by Khandelwal
et al.~\cite{Khandelwal2021-zi}.
In their quantum thermal machine, the LEP
is associated with the fastest aperiodic
approach to the steady state.
In our model, varying the ancilla coherence
drives the transition from nonoscillatory
to oscillatory relaxation, with the EP
corresponding to critical damping.
At the EP, the asymptotic exponential
relaxation rate is maximized within the
coupled $(y,z)$ sector, although the EP
does not uniquely optimize the asymptotic exponential relaxation rate of the full Bloch dynamics due to the
decoupled $x$ mode.
Thus, environmental coherence provides
control over both the spectral structure
and relaxation dynamics of the system.

Our analysis further demonstrates that
coherence-induced EPs are not restricted
to second order.
By including the free Hamiltonians of
the system and ancillas, we identified
EP3s in the exact finite-step collision map.
The resulting EP2 boundaries terminating
at EP3s resemble the exceptional-point
structure obtained by Am-Shallem
et al.~\cite{Am-Shallem2015-wq}
in the parameter space of driving strength
and detuning.
In the present model, the corresponding
control parameters are the ancilla coherence
and the system--ancilla detuning.
These results establish that environmental
coherence can control higher-order EP
structures beyond the minimal model.
We also showed that, within the present
model, EPs cannot occur in the absence
of ancilla coherence.

Our study has focused on a Markovian
collision model with independently prepared
qubit ancillas.
Extending the analysis to environments
with correlations and memory effects
would clarify their influence on
coherence-induced EPs.
More broadly, our results demonstrate that environmental coherence can be exploited to induce
and control Liouvillian exceptional points through effective coherent driving.

\begin{acknowledgments}
K.H. acknowledges financial support from JSPS KAKENHI
Grant No.~22K13971 and thanks S.~Inoue for fruitful discussions.
L.L. thanks Prof.~S.~Yan for his support.
\end{acknowledgments}

\appendix

\section{Collision map for arbitrary system and ancilla frequencies}
\label{app:general_map}

In this Appendix, we derive the affine
collision map in Eqs.~\eqref{eq:M} and
\eqref{eq:d_explicit} for arbitrary system and
ancilla frequencies.
We use the basis convention
\begin{equation}
    \sigma^z|0\rangle=|0\rangle,
    \qquad
    \sigma^z|1\rangle=-|1\rangle,
\end{equation}
with
$\sigma^+=|0\rangle\langle1|$ and
$\sigma^-=|1\rangle\langle0|$.
The parameters $\Delta$, $\bar{\omega}$,
$\Omega$, $C$, $R$, and $\phi$ are defined
in Eqs.~(\ref{eq:Delta_Omega}) and (\ref{eq:C_R_phi}) in Sec.~\ref{sec:collision_model}.
The total Hamiltonian during a collision is
\begin{equation}
    H
    =
    \frac{\omega_S}{2}\sigma_S^z
    +
    \frac{\omega_A}{2}\sigma_A^z
    +
    J
    \left(
        \sigma_S^+\sigma_A^-
        +
        \sigma_S^-\sigma_A^+
    \right).
    \label{eq:app_H}
\end{equation}
Since the interaction conserves the total number of excitations,
the Hamiltonian is block diagonal in the basis
$\{|00\rangle,|01\rangle,|10\rangle,|11\rangle\}$:
\begin{equation}
    H
    =
    \begin{pmatrix}
        \bar{\omega} & 0 & 0 & 0\\
        0 & \Delta/2 & J & 0\\
        0 & J & -\Delta/2 & 0\\
        0 & 0 & 0 & -\bar{\omega}
    \end{pmatrix}.
    \label{eq:app_H_matrix}
\end{equation}
The unitary operator associated with a collision of duration $\tau$ takes the form
\begin{equation}
    U=e^{-iH\tau}
    =
    \begin{pmatrix}
        e^{-i\bar{\omega}\tau}
        &0&0&0
        \\
        0
        &C-i\dfrac{\Delta R}{2}
        &-iJR
        &0
        \\
        0
        &-iJR
        &C+i\dfrac{\Delta R}{2}
        &0
        \\
        0&0&0
        &e^{i\bar{\omega}\tau}
    \end{pmatrix}.
    \label{eq:app_U}
\end{equation}
The quantities introduced in Sec.~\ref{sec:collision_model} satisfy
\begin{equation}
    C^2+
    \left(
        J^2+\frac{\Delta^2}{4}
    \right)R^2
    =1.
    \label{eq:app_identity}
\end{equation}

We write the system state in terms of its Bloch vector as
\begin{equation}
    \rho_S
    =
    \frac{1}{2}
    \begin{pmatrix}
        1+z & x-iy\\
        x+iy & 1-z
    \end{pmatrix},
    \label{eq:app_rhoS}
\end{equation}
and take the state of each incoming ancilla to be
\begin{equation}
    \rho_A
    =
    \frac{1}{2}
    \left(
        I_A+a\sigma_A^x+z_A\sigma_A^z
    \right)
    =
    \frac{1}{2}
    \begin{pmatrix}
        1+z_A & a\\
        a & 1-z_A
    \end{pmatrix}.
    \label{eq:app_rhoA}
\end{equation}
Here $z_A$ specifies the population imbalance of the ancilla, while
$a$ parametrizes its coherence in the eigenbasis of $\sigma_A^z$.
The physicality of the ancilla state requires
\begin{equation}
    a^2+z_A^2\leq 1.
    \label{eq:app_positivity}
\end{equation}

The system state after one collision is obtained by tracing out the
ancilla,
\begin{equation}
    \rho'_S
    =
    \operatorname{Tr}_A
    \left[
        U(\rho_S\otimes\rho_A)U^\dagger
    \right].
    \label{eq:app_partial_trace}
\end{equation}
Using the quantities defined in Eq.~\eqref{eq:C_R_phi}, evaluation of Eq.~\eqref{eq:app_partial_trace} gives the following transformation of the Bloch-vector components:
\begin{align}
    x'
    ={}&
    \left(
        C\cos\phi-\frac{\Delta R}{2}\sin\phi
    \right)x
    -
    \left(
        C\sin\phi+\frac{\Delta R}{2}\cos\phi
    \right)y
    \nonumber\\
    &\quad
    +aJR\sin\phi\,z,
    \label{eq:app_xprime}
    \\
    y'
    ={}&
    \left(
        C\sin\phi+\frac{\Delta R}{2}\cos\phi
    \right)x
    +
    \left(
        C\cos\phi-\frac{\Delta R}{2}\sin\phi
    \right)y
    \nonumber\\
    &\quad
    -aJR\cos\phi\,z,
    \label{eq:app_yprime}
    \\
    z'
    ={}&
    \frac{a\Delta JR^2}{2}x
    +
    aCJR\,y
    +
    \left(
        C^2+\frac{\Delta^2R^2}{4}
    \right)z
    +
    z_AJ^2R^2.
    \label{eq:app_zprime}
\end{align}
Using Eq.~(\ref{eq:app_identity}), the coefficient of $z$ in
Eq.~(\ref{eq:app_zprime}) may equivalently be written as
$1-J^2R^2$.

Equations~(\ref{eq:app_xprime})--(\ref{eq:app_zprime}) define the
affine transformation
\begin{equation}
    \bm r'=M\bm r+\bm d,
    \qquad
    \bm r=(x,y,z)^T,
    \label{eq:app_affine}
\end{equation}
where
\begin{equation}
M=
\begin{pmatrix}
A & -B & aJR\sin\phi\\
B & A & -aJR\cos\phi\\
\frac{a\Delta JR^2}{2} & aCJR
& C^2+\frac{\Delta^2R^2}{4}
\end{pmatrix},
\label{eq:app_M}
\end{equation}
and
\begin{equation}
    \bm d
    =
    \begin{pmatrix}
        0\\
        0\\
        z_AJ^2R^2
    \end{pmatrix}.
    \label{eq:app_d}
\end{equation}
Here, $A$ and $B$ are defined in Eq.~\eqref{eq:general_AB}.
Thus, the population imbalance $z_A$ of the incoming ancillas enters
the affine displacement, whereas their coherence $a$ modifies the
linear part of the collision map and hence its nontrivial spectrum.

\section{Lindblad form of the continuous-time dynamics}
\label{app:lindblad_form}
We show that the continuous-time Bloch equation Eq.~(\ref{eq:continuous_bloch}) in Sec.~\ref{subsec:continuous_limit} is equivalent to a GKSL master equation.
The Bloch equation derived there is
\begin{align}
    \dot{x}
    &=
    -\frac{g^2}{2}x,
    \label{eq:app_bloch_x}
    \\
    \dot{y}
    &=
    -\frac{g^2}{2}y-\kappa g z,
    \label{eq:app_bloch_y}
    \\
    \dot{z}
    &=
    \kappa g y-g^2z+g^2z_A.
    \label{eq:app_bloch_z}
\end{align}

Consider the master equation
\begin{equation}
    \frac{d\rho_S}{dt}
    =
    -i[H_{\mathrm{eff}},\rho_S]
    +
    \gamma_+\mathcal{D}[\sigma_S^+]\rho_S
    +
    \gamma_-\mathcal{D}[\sigma_S^-]\rho_S,
    \label{eq:app_lindblad}
\end{equation}
where
\begin{equation}
    H_{\mathrm{eff}}
    =
    \frac{\kappa g}{2}\sigma_S^x,
    \label{eq:app_Heff}
\end{equation}
and
\begin{equation}
    \gamma_+
    =
    \frac{g^2}{2}(1+z_A),
    \qquad
    \gamma_-
    =
    \frac{g^2}{2}(1-z_A).
    \label{eq:app_rates}
\end{equation}
Here, the dissipator is defined by
\begin{equation}
    \mathcal{D}[L]\rho
    :=
    L\rho L^\dagger
    -
    \frac{1}{2}
    \left\{
        L^\dagger L,\rho
    \right\}.
    \label{eq:app_dissipator}
\end{equation}
Since the physicality of the ancilla state requires
$|z_A|\leq1$, both rates in Eq.~(\ref{eq:app_rates}) are
non-negative.

To verify the equivalence between
Eq.~(\ref{eq:app_lindblad}) and the Bloch equation above, we write
the system state as
\begin{equation}
    \rho_S
    =
    \frac{1}{2}
    \begin{pmatrix}
        1+z & x-iy\\
        x+iy & 1-z
    \end{pmatrix}.
    \label{eq:app_density_matrix}
\end{equation}
The commutator with the effective Hamiltonian is
\begin{equation}
    -i[H_{\mathrm{eff}},\rho_S]
    =
    \frac{\kappa g}{2}
    \left(
        -z\sigma_S^y+y\sigma_S^z
    \right).
    \label{eq:app_hamiltonian_term}
\end{equation}
Thus, the effective Hamiltonian generates a rotation in the
$(y,z)$ plane.

For the dissipative terms, direct evaluation using
$\sigma^+=|0\rangle\langle1|$ and
$\sigma^-=|1\rangle\langle0|$ gives
\begin{equation}
    \mathcal{D}[\sigma_S^+]\rho_S
    =
    \begin{pmatrix}
        \dfrac{1-z}{2}
        &
        -\dfrac{x-iy}{4}
        \\[2mm]
        -\dfrac{x+iy}{4}
        &
        -\dfrac{1-z}{2}
    \end{pmatrix},
    \label{eq:app_Dplus}
\end{equation}
and
\begin{equation}
    \mathcal{D}[\sigma_S^-]\rho_S
    =
    \begin{pmatrix}
        -\dfrac{1+z}{2}
        &
        -\dfrac{x-iy}{4}
        \\[2mm]
        -\dfrac{x+iy}{4}
        &
        \dfrac{1+z}{2}
    \end{pmatrix}.
    \label{eq:app_Dminus}
\end{equation}
The rates in Eq.~(\ref{eq:app_rates}) satisfy
\begin{equation}
    \gamma_++\gamma_-=g^2,
    \qquad
    \gamma_+-\gamma_-=g^2z_A.
    \label{eq:app_rate_relations}
\end{equation}
Substituting Eqs.~(\ref{eq:app_hamiltonian_term})--%
(\ref{eq:app_rate_relations}) into
Eq.~(\ref{eq:app_lindblad}) and comparing the coefficients of the
Pauli matrices reproduces
Eqs.~(\ref{eq:app_bloch_x})--(\ref{eq:app_bloch_z}).
Hence, Eq.~(\ref{eq:app_lindblad}) is the Lindblad representation
of the continuous-time Bloch dynamics derived in
Sec.~\ref{subsec:continuous_limit}.

\section{Algebraic classification of spectral degeneracies}
\label{app:degeneracies}

In this Appendix, we classify the spectral degeneracies of the
collision map introduced in Sec.~II and determine the conditions
under which they constitute exceptional points.
We first establish the absence of exceptional points for
incoherent ancillas and then examine the geometric and algebraic
multiplicities of degenerate eigenvalues in the region
$a\neq0$ and $0<k<1$.
The resulting classification reveals a cusp structure of the discriminant-zero curve in the coefficient plane.
The boundary cases $k=0$ and $k=1$ are considered separately.

For convenience, we introduce
\begin{equation}
    h:=\frac{\Delta R}{2},\qquad
    u:=JR.
\end{equation}
The parameter $k$ defined in Sec.~IV
then satisfies $k=u^2$.
The quantities $A$ and $B$ defined in
Eq.~\eqref{eq:general_AB} take the form
\begin{equation}
    A=C\cos\phi-h\sin\phi,\qquad
    B=C\sin\phi+h\cos\phi.
\end{equation}
Furthermore,
\begin{equation}
    C^2+h^2+u^2=1.
\end{equation}
These definitions imply
\begin{equation}
    A^2+B^2=1-k.
    \label{eq:AB_relation_app}
\end{equation}
The linear part of the affine collision map is
\begin{equation}
M=
\begin{pmatrix}
A & -B & au\sin\phi\\
B & A & -au\cos\phi\\
ahu & aCu & 1-k
\end{pmatrix}.
\label{eq:M_general_app}
\end{equation}

The characteristic polynomial of $M$ is
\begin{equation}
P(\lambda)
:=\det(\lambda I-M)
=\lambda^3+c_2\lambda^2+c_1\lambda+c_0,
\label{eq:charpoly_app}
\end{equation}
where
\begin{align}
c_2&=k-1-2A,\\
c_1&=(1-k)(1+2A)+a^2kA,\\
c_0&=-(1-k)(1-k+a^2k).
\end{align}
With the substitution
\begin{equation}
    x:=\lambda+\frac{c_2}{3},
\end{equation}
the characteristic equation takes the depressed-cubic form
\begin{equation}
    x^3+px+q=0,
    \label{eq:depressed_cubic_app}
\end{equation}
with
\begin{align}
p&=c_1-\frac{c_2^2}{3},\\
q&=\frac{2c_2^3}{27}
-\frac{c_1c_2}{3}+c_0.
\end{align}
Its discriminant is
\begin{equation}
    D=-4p^3-27q^2.
    \label{eq:discriminant_app}
\end{equation}
A spectral degeneracy occurs if and only if $D=0$.

\subsection{Absence of exceptional points for $a=0$}

For incoherent ancillas, $a=0$, Eq.~\eqref{eq:M_general_app}
reduces to
\begin{equation}
M\big|_{a=0}
=
\begin{pmatrix}
A&-B&0\\
B&A&0\\
0&0&1-k
\end{pmatrix}.
\label{eq:M_a0}
\end{equation}
Its eigenvalues are
\begin{equation}
    \lambda_\pm=A\pm iB,\qquad
    \lambda_z=1-k.
    \label{eq:eigen_a0}
\end{equation}
The matrix in Eq.~\eqref{eq:M_a0} is normal and therefore
diagonalizable over the complex numbers, including at
spectral degeneracies.
Consequently, all degeneracies at $a=0$ are semisimple.
Nonzero ancilla coherence is thus necessary for the
occurrence of exceptional points in the present model.

\subsection{Exceptional points in the interior region}

We now restrict the analysis to
\begin{equation}
    a\neq0,\qquad 0<k<1.
    \label{eq:interior_condition}
\end{equation}
We first determine the geometric multiplicity of degenerate
eigenvalues and then distinguish second- and third-order
exceptional points by their algebraic multiplicities.

\subsubsection{Geometric multiplicity of degenerate eigenvalues}

Suppose that $D=0$, and let $\lambda_d$ denote the
degenerate eigenvalue.
Since $P(\lambda)$ is a real cubic polynomial,
$\lambda_d$ must be real; otherwise, its complex conjugate
would also be a multiple root, which is impossible for a cubic.
Moreover, $P(\lambda_d)=0$ implies that
$M-\lambda_d I$ is singular, so that
\begin{equation}
    \rank(M-\lambda_d I)\leq2.
\end{equation}
We show that equality necessarily holds.

Assume, to the contrary, that
\begin{equation}
    \rank(M-\lambda_d I)\leq1.
    \label{eq:rank_assumption}
\end{equation}
All $2\times2$ minors of $M-\lambda_d I$ must then vanish.
In particular,
\begin{equation}
\det
\begin{pmatrix}
A-\lambda_d&-B\\
B&A-\lambda_d
\end{pmatrix}
=(A-\lambda_d)^2+B^2=0.
\end{equation}
Since $A$, $B$, and $\lambda_d$ are real, this requires
\begin{equation}
    \lambda_d=A,\qquad B=0.
    \label{eq:A_lambda_B0}
\end{equation}
The matrix consequently takes the form
\begin{equation}
M-\lambda_d I
=
\begin{pmatrix}
0&0&au\sin\phi\\
0&0&-au\cos\phi\\
ahu&aCu&1-k-A
\end{pmatrix}.
\label{eq:N_rank1}
\end{equation}
Under Eq.~\eqref{eq:interior_condition}, $au\neq0$.
Hence at least one of the first two entries in the
third column is nonzero.
For the rank to be at most one, the first two columns
must therefore vanish, requiring
\begin{equation}
    ahu=aCu=0,
\end{equation}
or equivalently,
\begin{equation}
    h=C=0.
\end{equation}
However, $C^2+h^2=1-k$ then implies $k=1$,
in contradiction with Eq.~\eqref{eq:interior_condition}.

Thus,
\begin{equation}
    \rank(M-\lambda_d I)=2,
    \label{eq:rank2_general}
\end{equation}
and the rank-nullity theorem yields
\begin{equation}
    m_{\rm geo}(\lambda_d)
    =\dim\ker(M-\lambda_d I)=1.
    \label{eq:nullity1_general}
\end{equation}
This result applies to every degenerate eigenvalue
in the region specified by Eq.~\eqref{eq:interior_condition},
irrespective of its algebraic multiplicity.

\subsubsection{Second-order exceptional points}
Consider a degeneracy satisfying
\begin{equation}
    D=0,\qquad (p,q)\neq(0,0).
    \label{eq:EP2_general_result}
\end{equation}
These conditions imply a double root $\lambda_d$ and a distinct simple root.
Since the degenerate eigenvalue has geometric multiplicity one but the algebraic multiplicity is two,
the Bloch matrix contains a second-order Jordan block and is therefore at an EP2.

\subsubsection{Third-order exceptional points and cusp structure}

A triple root occurs if and only if
\begin{equation}
    p=q=0.
    \label{eq:triple_condition}
\end{equation}
Equation~\eqref{eq:depressed_cubic_app} then reduces
to $x^3=0$, and the three eigenvalues coincide at
\begin{equation}
    \lambda_{\rm tr}
    =-\frac{c_2}{3}
    =\frac{1-k+2A}{3}.
    \label{eq:lambda_triple}
\end{equation}
The characteristic polynomial becomes
\begin{equation}
    P(\lambda)=(\lambda-\lambda_{\rm tr})^3,
\end{equation}
so that $m_{\rm alg}(\lambda_{\rm tr})=3$.
Equation~\eqref{eq:nullity1_general} gives
$m_{\rm geo}(\lambda_{\rm tr})=1$, and hence
\begin{equation}
    m_{\rm geo}(\lambda_{\rm tr})=1
    <m_{\rm alg}(\lambda_{\rm tr})=3.
\end{equation}
Since the triple eigenvalue has only one
linearly independent eigenvector, the Jordan normal form
consists of a single third-order block,
\begin{equation}
    J_3(\lambda_{\rm tr})
    =
    \begin{pmatrix}
    \lambda_{\rm tr}&1&0\\
    0&\lambda_{\rm tr}&1\\
    0&0&\lambda_{\rm tr}
    \end{pmatrix}.
\end{equation}
Thus, every triple eigenvalue in the interior region $a\neq0$ and $0<k<1$ constitutes an EP3.

The relation between EP2s and EP3s is particularly transparent in the $(p,q)$ plane.
The degeneracy condition $D=0$ becomes
\begin{equation}
    q=\pm\frac{2}{3\sqrt{3}}(-p)^{3/2},
    \qquad p\leq0.
    \label{eq:cusp_pq}
\end{equation}
This relation defines a semicubical cusp whose two branches meet at $p=q=0$.
Away from the cusp, the characteristic polynomial has a double root and a distinct simple root, whereas at the cusp all three roots coincide.
For the collision model, physically realizable points on these branches are EP2s, and a realizable cusp point in the interior region is an EP3.

The cusp structure in the coefficient plane provides an algebraic interpretation of the exceptional-point boundaries shown in Fig.~\ref{fig:general_EP}.
For fixed $J\tau$ and $\bar{\omega}$, the coefficients $p$ and $q$ are functions of the physical parameters $(\Delta/J,a)$.
The EP boundaries in Fig.~\ref{fig:general_EP} are obtained by imposing the discriminant condition
$D=0$ on these functions, while the EP3s are determined by the simultaneous conditions $p=q=0$.

For the parameters used in Fig.~\ref{fig:general_EP}, the Jacobian determinant of $(p,q)$ with respect to $(\Delta/J,a)$ is approximately $(\mp 5.49\times10^{-5})$
at the EP3s with positive and negative detuning, respectively, and is therefore nonzero at both points.
By the inverse function theorem, the semicubical cusp in the coefficient plane is therefore locally preserved under the transformation to the physical parameter plane,
accounting for the cusp-type structure of the EP2 boundaries near each EP3 in Fig.~\ref{fig:general_EP}.

\subsection{Boundary cases}
We finally consider the boundaries $k=0$ and $k=1$,
which are excluded from Eq.~\eqref{eq:interior_condition}.

For $k=0$, $u=0$ and $A^2+B^2=1$, giving
\begin{equation}
M\big|_{k=0}
=
\begin{pmatrix}
A&-B&0\\
B&A&0\\
0&0&1
\end{pmatrix}.
\end{equation}
This matrix is normal and therefore diagonalizable.
Any spectral degeneracy at $k=0$ is semisimple.

For nonzero $J$, the boundary $k=1$ is attained only at resonance, $\Delta=0$, and for collision angles $J\tau=\pi/2+m\pi$, where $m$ is an integer.
For $k=1$, the identities
$A^2+B^2=1-k$ and $C^2+h^2=1-k$
imply $A=B=C=h=0$.
Equation~\eqref{eq:M_general_app} then becomes
\begin{equation}
M\big|_{k=1}
=
\begin{pmatrix}
0&0&au\sin\phi\\
0&0&-au\cos\phi\\
0&0&0
\end{pmatrix}.
\label{eq:M_k1}
\end{equation}
For $a\neq0$, this matrix satisfies
\begin{equation}
    \rank M=1,\qquad M^2=0,
\end{equation}
and has the characteristic polynomial
$P(\lambda)=\lambda^3$.
The algebraic and geometric multiplicities of
the triple eigenvalue $\lambda=0$ are therefore
\begin{equation}
    m_{\rm alg}(0)=3,\qquad
    m_{\rm geo}(0)=2,
\end{equation}
respectively.
Thus, for the triple degeneracy, there are only two linearly independent eigenvectors,
indicating that the Jordan normal form consists of a second-order block and a first-order block,
\begin{equation}
    J_2(0)\oplus J_1(0).
\end{equation}
The degeneracy is thus defective but does not constitute an EP3.
For $a=0$, the matrix vanishes identically and the triple degeneracy is semisimple.

These boundary cases illustrate that eigenvalue multiplicity alone does not determine the Jordan structure.
The EP2 and EP3 conditions derived above apply to the interior region $a\neq0$ and $0<k<1$.

\bibliography{references}

\end{document}